\documentclass[runningheads]{llncs}
\usepackage{url}

\usepackage{hyperref}
\usepackage{type1cm}        
\usepackage{makeidx}         
\usepackage{graphicx}        

\usepackage{multicol}        
\usepackage[bottom]{footmisc}

\usepackage{newtxtext}       %
\usepackage[varvw]{newtxmath}       

\usepackage{bm}
\usepackage{siunitx}

\newcounter{algorithm}

\begin{document}

\mainmatter              
\title{Weighted likelihoods complement particle filter practice to account for observation noise misspecification}
\titlerunning{WoL particle filters}  
%
\author{Hans Reimann\inst{1} \and Alexander Klaus\inst{2} \and Sebastian Reich\inst{3}}
\authorrunning{Hans Reimann et al.} 
%
\tocauthor{Hans Reimann, Alexander Klaus, and Sebastian Reich}

\institute{Ruprecht-Karls-University Heidelberg, Heidelberg, Germany\\
\email{reimann@math.uni-heidelberg.de} \and
University of Mannheim, Mannheim, Germany
\email{alexander.klaus@students.uni-mannheim.de} \and
University of Potsdam, Potsdam, Germany\\
\email{sebastian.reich@uni-potsdam.de}}

\maketitle              

\begin{abstract}

We study the weighted observation likelihood particle filter (WoL PF), which adjusts the Bayesian update step via a weighted cross-entropy to obtain robustness against observation likelihood misspecification. We analyse the sub-optimality of the WoL PF given a well-specified observation likelihood via a bound on the error of expectations against the information-optimal Bayesian filter. We propose combinations of the WoL PF with tempering and localisation practices and explore accuracy compared to standard particle filters under well-specified and misspecified observation likelihoods in a SEIR model, the Lorenz-63 model (tempering) and the Lorenz-96 model (localisation). The WoL variants reduce filter divergence under observation contamination (SEIR, Lorenz-63) and improve state estimation (Lorenz-96). 

\end{abstract}
\section{Introduction}\label{sec:intro}
State estimation in hidden Markov models is a widely established challenge across research fields with a rich literature covering theory, methods and applications (see e.g. \cite{anderson2012optimal,reich2015probabilistic,evensen2022data}). Given linear state and observation dynamics with Gaussian signal and observation noise, the exact solution to the filtering problem can be fully characterised by the celebrated Kalman filter \cite{kalman1960new}. Under non-linear dynamics, the Kalman filter can no longer be employed directly, yet approximate approaches, e.g. via the family of ensemble Kalman filters (EnKFs) \cite{evensen2009data}, still show remarkable success in practice. As a known limitation, Kalman filter approaches require assuming Gaussian observation noise causing sensitivity to misspecification \cite{duran2024outlier}. 

The alternative, principled approach to Bayesian filtering is the family of particle filters (PFs) \cite{gordon1993novel}. PFs maintain an atomic approximation of the filtering distribution to enable Monte Carlo estimation when analytic evaluation is not tractable. While they provide consistent estimators in the particle limit, they are subject to several practical limitations. In particular, basic PFs require the number of particles to grow exponentially in the state dimension \cite{van2015nonlinear,vetra2018state,van2019particle}. Remedies explored to this end include tempering \cite{beskos2014stability,kantas2014sequential} and localisation \cite{schenk2022two,rojahn2023particle}. 

Unlike Kalman filters, PFs can accommodate arbitrary Markov processes and observation likelihoods. As discussed in \cite{boustati2020generalised}, they still rely strongly on the assumed model being well-specified w.r.t. the true data generating mechanism. Accuracy and optimality can deteriorate strongly when the assumed model dynamics do not reflect reality. Approximate methods can improve inference over exact methods in such instances \cite{knoblauch2019generalized}. One approach to design such approximate methods robust to likelihood misspecification is generalised Bayesian inference (see \cite{bissiri2016general,jewson2018principles,knoblauch2019generalized}). It replaces the Kullback--Leibler divergence in regular Bayesian information processing by some alternative discrepancy measure with desirable properties. The obtained generalised posteriors are closely related to Gibbs posteriors in PAC-Bayesian learning (see \cite{mcallester1998some}) and likelihood-free Bayesian inference (see \cite{sisson2011likelihood}). 

This work explores generalised particle filters, i.e. particle filters approximating such generalised posteriors, pioneered in \cite{boustati2020generalised} in combination with the weighted cross-entropy discrepancy in \cite{duran2024outlier}. Since robustness under misspecification was established for a single update step, we are interested in sub-optimality under well-specified likelihoods. Moreover, we want to explore their performance in conjunction with strategies adapting PFs to high dimensions, i.e. tempering and localisation, via simulation experiments.

\paragraph{Contribution and structure.}

We propose novel methodology, supported by a basic theoretical analysis and simulation studies.
\begin{itemize}
    \item We derive the weighted observation likelihood (WoL) particle filter as an accessible variant of generalised particle filters with design choices.
    \item We prove an upper bound on the expected absolute error of the WoL PF against the information-optimal posterior for bounded test functions under well-specified observation likelihoods.
    \item We provide simulation studies of the WoL PF under different design choices and observation noise misspecification in
    \begin{itemize}
        \item estimation of the reproduction number in a SEIR model with multiplicative observation error,
        \item state estimation in the Lorenz-63 model with PF tempering based on \cite{lang2022bayesian}, and
        \item state estimation in the Lorenz-96 model with PF localisation based on \cite{schenk2022two}.
    \end{itemize}
\end{itemize}

After a brief problem setup and notation of the considered hidden Markov models, we derive the WoL PF and its error propagation in Sect.~\ref{sec:WoL_PF} via a brief background on particle filters and generalised posteriors. The simulation experiments follow in Sect.~\ref{sec:sim} in the stated order and we close with discussion and conclusion in Sect.~\ref{sec:disc_conc}.

\paragraph{Setup and notation.}

We follow the introduction in \cite{boustati2020generalised} for general state-space hidden Markov models (HMMs). We are interested in a latent signal process $\{x_t\}_{t\geq0}$ which cannot be observed directly but only via an observation process $\{y_t\}_{t\geq1}$. The general state-space HMM takes the form
\begin{align}
    x_0&\sim\pi_0(x_0)\label{eqn:prior}&\\
    x_t|x_{t-1}&\sim f(x_t\,|\,x_{t-1}),&t\geq1\label{eqn:Markov_kernel}\\
    y_t|x_t&\sim\ell(y_t\,|\,x_t),&t\geq1\label{eqn:likelihood}
\end{align}
with $x_t\in\mathcal{X}\subset\mathbb{R}^{d_x}$ for $t\geq0$ and $y_t\in\mathcal{Y}\subset\mathbb{R}^{d_y}$ for $t\geq1$. We refer to \eqref{eqn:prior} as the initial prior distribution, to \eqref{eqn:Markov_kernel} as the Markov kernel, and to \eqref{eqn:likelihood} as the assumed observation likelihood. The filtering distribution at time $t\ge0$ is the posterior distribution of the unobservable signal $x_t$ given all available observations $y_{1:t}$. It can be recursively stated via the Markov transition kernel and Bayes' rule in 
\begin{align}
    \pi_{t}(x_{t}\,|\, y_{1:(t-1)})&=\int_{\mathcal{X}} f(x_t\,|\,x_{t-1})\,\pi_{t-1}(dx_{t-1}\,|\, y_{1:(t-1)})\label{eqn:forward}\quad\text{and}\\
    \pi_t(x_t\,|\, y_{1:t})&\propto\ell(y_t\,|\,x_t)\,\pi_{t}(x_{t}\,|\, y_{1:(t-1)})\label{eqn:Bayes}\,.
\end{align}
For an arbitrary, fixed sequence of observations $y_{1:t}$, inference in $x_t$ is frequently concerned with expectations of test functions w.r.t. the posterior
\begin{equation*}
    \pi_t[\varphi]=\int_\mathcal{X}\varphi(x_t)\pi_t(dx_t\,|\, y_{1:t})
\end{equation*}
with $\varphi\in B(\mathcal{X})$ and $B(\mathcal{X})$ the space of bounded Borel measurable functions.  Following \cite{boustati2020generalised}, we denote with $\mathcal{B}(\mathcal{X})$ the Borel subsets of $\mathcal{X}$. We denote the Dirac measure via $\delta_{x_0}(dx)$ for $x_0\in\mathcal{X}$ with  $\int_\mathcal{X}\varphi(x)\delta_{x_0}(dx)=\varphi(x_0)$.
\section{Generalised particle filters via weighted likelihoods}\label{sec:WoL_PF}
\subsection{Particle filters}\label{sec:PF}
Via sequential importance sampling and resampling, particle filters apply the recursion in \eqref{eqn:forward} and \eqref{eqn:Bayes} to an ensemble of particles. The particle ensemble is then employed for Monte Carlo estimation of posterior expectations. Particle filter variants differ in how they propagate samples.

Given an ensemble of $M\in\mathbb{N}$ particles $\{x_{t-1}^{(i)}\}_{i=1}^M$ of the posterior distribution $\pi_{t-1}(\,\cdot\,|\, y_{1:(t-1)})$, the Markov step in \eqref{eqn:forward} is applied via importance sampling with draws $\widetilde{x}_{t}^{(i)}\sim\mu_t(x_t\,|\,x_{1:(t-1)}^{(i)},\,y_{1:t})$ from a proposal $\mu_t$ and weights $w_t^{(i),f}\propto\frac{f(\widetilde{x}_{t}^{(i)}\,|\,x^{(i)}_{t-1})}{\mu_t(\widetilde{x}_{t}^{(i)}\,|\,x_{1:(t-1)}^{(i)},\,y_{1:t})}$. Bayes' formula in \eqref{eqn:Bayes} again weights the sample according to the likelihood $\ell(y_t\,|\,\widetilde{x}_{t}^{(i)})$. In combination this passes the empirical distribution of the proposal to an atomic measure approximating the posterior $\pi_t$ resulting in
\begin{equation}\label{eq:weights}
    \widehat{\pi}_t^M[\varphi]=\sum_{i=1}^Mw_t^{a,(i)}\varphi(\widetilde{x}_t^{(i)})\quad\text{with}\quad w_t^{a,(i)}\propto w_t^{(i),f}\,\ell(y_t\,|\,\widetilde{x}_t^{(i)}),\quad\sum_{i=1}^Mw_t^{a,(i)}=1\,.
\end{equation}
A resampling step with $x_t^{(i)}\sim\sum_{j=1}^Mw_t^{a,(j)}\delta_{\widetilde{x}_{t}^{(j)}}$ can be employed to recover a particle ensemble $\{x_t^{(i)}\}_{i=1}^M$ of the posterior $\pi_t$ and the Monte Carlo estimator
\begin{equation*}
    \pi_t^M[\varphi]=\frac{1}{M}\sum_{i=1}^M\varphi(x_t^{(i)})\,.
\end{equation*}
This closes the recursion in \eqref{eqn:forward} and \eqref{eqn:Bayes}. The popular bootstrap particle filter (BPF) \cite{gordon1993novel} chooses the proposal distribution $\mu_t$ directly as the Markov kernel $f$ in \eqref{eqn:Markov_kernel} leading to a simplified weight $w_t^{a,(i)}\propto\ell(y_t\,|\,\widetilde{x}_{t}^{(i)})$. The importance sampling and resampling steps introduce additional variance to the estimator. In many cases particle filters are subject to particle degeneracy, the phenomenon of the majority of the weight concentrating on only a few particles.

\paragraph{Tempering and jittering.}
Tempering (or annealing) combined with particle jittering \cite{beskos2014stability,kantas2014sequential} can counteract particle degeneracy and maintain reliable estimation. To evaluate sample quality, we employ the effective sample size (ESS) \cite{elvira2022rethinking} 
\begin{equation*}
    \widetilde{M}_t=\left(\sum_{i=1}^M\left(w_t^{a,(i)}\right)^2\right)^{-1}\,.
\end{equation*}

Tempering bridges the transition from prior to posterior in \eqref{eqn:Bayes} via a sequence of temperatures $0=\gamma_0<\ldots<\gamma_S=1$ for $S\in\mathbb{N}$ and corresponding tempered posterior distributions
\begin{equation*}
    \pi_t^s(dx_t)\propto\exp\left(\gamma_s\,\log\ell(y_t\,|\,x_{t})\right)\pi_{t}(dx_{t}\,|\, y_{1:(t-1)})
\end{equation*}
to maintain the ESS above a specified threshold. Each posterior produces new weights corresponding to the temperature $\gamma_s$ and the particle ensemble is resampled given these weights to produce an empirical distribution at that temperature. Jittering, e.g. via MCMC, is employed as required to avoid particle duplicates.

The challenge lies in specifying the algorithm, such as the ESS threshold, the number and sequence $\gamma_0,\ldots,\gamma_S$ of temperatures, and the resampling and jittering schemes. We refer to \cite{kantas2014sequential,lang2022bayesian} for precise algorithms and additional details.
\paragraph{Localisation in Gaussian mixture PFs.}

Localisation exploits the spatial structure of the signal. Each signal state is updated individually using only observations within a local radius. The approach was explored in PFs in \cite{reich2015probabilistic,penny2016local,potthast2019localized} and combined with Gaussian mixtures to produce the localised mixture coefficients PF (LMCPF) in \cite{schenk2022two,rojahn2023particle}. Following \cite{potthast2019localized,schenk2022two}, we assume a conditionally Gaussian observation likelihood $\ell(y_t\,|\,x_{t})\propto\exp(-\frac{1}{2}\|y_t-Hx_t\|^2_R)$ with linear observation operator $H$ and observation covariance matrix $R$. For $x_{j;t}$ with $j=1,\ldots,d_x$, the local update in \eqref{eqn:Bayes} only uses the observations $y_{[j];t}$ within a distance $2L$ of component $j$ for a localisation radius $L$. Furthermore, the local $R_{[j]}$ may include weights decreasing with the distance such as Gaspari--Cohn weights \cite{gaspari1999construction}. Together with an orthogonal projection onto the subspace spanned by the particles, this produces a local, subspace observation likelihood $\ell_{\mathrm{loc}}$ that remains Gaussian and replaces the likelihood in the regular PF, e.g. $w_t^{a,(i)}\propto\ell_{\mathrm{loc}}(y_t\,|\,\widetilde{x}_{t}^{(i)})$ for the BPF (see \cite[Eq.~(24)]{schenk2022two} and \cite{potthast2019localized}).

The LMCPF in \cite{schenk2022two,rojahn2023particle} additionally replaces the atomic distributions by Gaussian mixture distributions employing the particles as means and the atomic weights as the mixture weights. All mixture components share the covariance matrix
\begin{equation*}
    B_t(\kappa)=\frac{\kappa}{M-1}\,\sum_{i=1}^M (\widetilde{x}_{t}^{(i)}-\bar{x}_t)(\widetilde{x}_{t}^{(i)}-\bar{x}_t)^T\quad\text{with}\quad\bar{x}_t=\frac{1}{M}\sum_{i=1}^M \widetilde{x}_{t}^{(i)}
\end{equation*}
with inflation parameter $\kappa>0$ to be specified. The posterior distribution for the corresponding Gaussian mixture prior and (localised) Gaussian likelihood is available in closed form \cite{anderson2012optimal} and is again a Gaussian mixture distribution. This introduces an additive shift to the particles towards the observation akin to the shift via the innovation in the LETKF \cite{hunt2007efficient}. The recursion closes with resampling from the posterior distribution, e.g. via stratified resampling in \cite{schenk2022two}. The inflation $\kappa$ was identified as the most impactful LMCPF parameter to account for general model misspecification \cite{schenk2022two}. It steers the magnitude of the additive particle shift. Again, we refer to \cite{schenk2022two,rojahn2023particle} for specification of algorithmic details.
\subsection{Generalised Bayesian inference}
Bayesian inference can be approached in terms of information processing with information in the sense of \cite{kullback1997information}. In a simplified notation for the single Bayesian update step and for an arbitrary, fixed observation $y\in\mathcal{Y}$, \eqref{eqn:Bayes} can be restated via
\begin{equation}\label{eqn:cross_ent}
    \pi(x\,|\, y)\propto\ell(y\,|\,x)\,\pi_0(x)=\exp\left(-\widehat{\mathrm{CE}}[p\|\ell(\,\cdot\,|\,x)]\right)\,\pi_0(x)
\end{equation}
with $\widehat{\mathrm{CE}}$ the one-sample estimator of the cross-entropy
\begin{equation*}
    \mathrm{CE}[p\|\ell(\,\cdot\,|\,x)]=\mathbb{E}_p[-\log\ell(Y\,|\,x)]\,.
\end{equation*}
In a well-specified model, the evidence
\begin{equation*}
    p(y)=\int\ell(y\,|\,x)\,\pi_0(dx)
\end{equation*}
generates the data and the Bayesian update is information optimal in the sense of \cite{zellner1988optimal}, i.e. input information matches output information.

When the true data generating process is not accurately represented by the evidence, e.g. due to misspecification of the observation likelihood, this optimality no longer holds and approximate methods can improve inference \cite{knoblauch2019generalized}. In generalised Bayesian inference, the cross-entropy in \eqref{eqn:cross_ent} is replaced by an alternative discrepancy measure $\mathrm{L}$ favourable under misspecification. The result is the generalised posterior 
\begin{equation}\label{eqn:gen_post}
    \pi_{\mathrm{L}}(x\,|\, y)\propto\exp\left(-\widehat{\mathrm{L}}[p\|\ell(\,\cdot\,|\,x)]\right)\,\pi_0(x)\,.
\end{equation}
The regular Bayes posterior is recovered as a special case.

What makes a discrepancy measure $\mathrm{L}$ favourable depends on the context. Under observation likelihood misspecification in tail decay, posterior robustness may be required to control the effect of outliers on the posterior (see e.g. \cite{altamirano2023robust,altamirano2023robust2}). While generalised Kalman filters in \cite{duran2024outlier,reimann2026robEnKF} additionally require conjugacy to recover closed-form parameter updates, particle filters benefit from cheap, tractable discrepancies suiting the atomic distribution at the update. We utilise the weighted cross-entropy (WCE) in \cite{duran2024outlier} adjusted as in \cite{reimann2026mitigating}, which weights the normalised log-likelihood via a function $k:\mathcal{Y}\times\mathcal{X}\to[0,1]$ with a scaling factor $2$. For an arbitrary, fixed observation $y\in\mathcal{Y}$, the one-sample estimator of the scaled weighted cross-entropy is given by 
\begin{equation*}
    \widehat{\mathrm{WCE}}[p\|\ell(\,\cdot\,|\,x)]=-2k^2(y,x)\log\ell_+(y\,|\,x)\,,
\end{equation*}
where $\ell_+$ is the observation likelihood normalised such that 
\begin{equation*}
    -\log\ell(y\,|\,x)=-\log\ell_+(y\,|\,x)+C
\end{equation*}
with $C=\inf_{y'\in\mathcal{Y}}\left[-\log\ell(y'\,|\,x)\right]$ assumed independent of $x$, and $-\log\ell_+(y\,|\,x)\geq0$ with equality at the mode.

Placing the estimator in \eqref{eqn:gen_post}, we obtain the corresponding WCE posterior
\begin{equation}\label{eqn:wce_bayes}
   \widetilde{\pi}(x\,|\, y)\propto\exp\left(2k^2(y,x)\log\ell_+(y\,|\,x)\right)\,\pi_0(x)\,.
\end{equation}
The case $k^2\equiv\frac{1}{2}$ recovers the regular posterior and $k^2\leq\frac{1}{2}$ bridges prior and posterior. The case $k^2\geq\frac{1}{2}$ appears unintuitive as it overshoots the regular (optimal) posterior, but results in \cite{reimann2026robEnKF} suggest that this improves stability in filtering via balancing robustness, as long as $k^2\approx\frac{1}{2}$ is maintained on average. 

We choose the weight function $k$ as the adjusted inverse multiquadric (IMQ) kernel
\begin{equation*}
    k^2(y,x)=\left(1+\frac{d_{\ell}(x,y)}{q^2}\right)^{-1}
\end{equation*}
with parameter $q^2>0$ and $d_\ell$ some distance measure between state and observation suiting the likelihood. For Gaussian observation likelihoods $-\log\ell_+(y\,|\,x)=\frac{1}{2}\|y-h(x)\|^2_R$ with state-to-observation map $h:\mathcal{X}\to\mathcal{Y}$, we specify $d_{\ell}(x,y)=\|y-h(x)\|^2_R$, the squared Mahalanobis distance \cite{mahalanobis2018generalized}, and $q^2=d_y$ via the tuning heuristic in \cite{reimann2026robEnKF}. This follows the similar choice in related contexts in \cite{altamirano2023robust,altamirano2023robust2,duran2024outlier,reimann2026robEnKF}.

We refer to \cite{bissiri2016general,jewson2018principles,knoblauch2019generalized} for additional details on generalised Bayesian inference and to \cite{boustati2020generalised} for a more thorough discussion of generalised particle filters.
\subsection{Weighted observation likelihood particle filter}
Following \cite{duran2024outlier}, we call the particle filter replacing \eqref{eqn:Bayes} with \eqref{eqn:wce_bayes} the weighted observation likelihood (WoL) PF. The weights in \eqref{eq:weights} change accordingly and resampling from the atomic measure then produces a particle ensemble of the WCE posterior $\widetilde{\pi}_t$. 

Akin to the stochastic EnKF in \cite{duran2024outlier}, we consider two variants. The form derived above
\begin{equation*}
    \widetilde{w}_t^{a,(i)}\propto w_t^{(i),f}\exp\left(2k^2(y_t,\widetilde{x}_{t}^{(i)})\log\ell_+(y_t\,|\,\widetilde{x}_{t}^{(i)})\right)
\end{equation*}
is referred to as the \emph{per-particle} variant. When replacing the individual particle in each weight function by the particle mean $\bar{x}_{t}$, so
\begin{equation*}
    \widetilde{w}_t^{a,(i)}\propto w_t^{(i),f}\exp\left(2k^2(y_t,\bar{x}_{t})\log\ell_+(y_t\,|\,\widetilde{x}_{t}^{(i)})\right)\,,
\end{equation*}
we refer to it as the \emph{average-particle} variant. The per-particle variant suits the Gaussian mixture structure of the LMCPF recovering an adjusted variant of the WoL Kalman filter in \cite{duran2024outlier} for each mixture component. The average-particle variant complements tempering serving as a final temperature $\gamma_S=2k^2(y_t,\bar{x}_{t})$ informed by the observation.
\paragraph{Posterior robustness.}
Robustness to observation model misspecification of the WCE posterior with an IMQ weight function was stated in \cite{duran2024outlier} in the context of the WoL Kalman filter, i.e. linear observation operator and Gaussian prior, and in \cite{reimann2026mitigating} for general non-linear observation operators and priors for the single assimilation step. Robustness of generalised posteriors refers to global bias robustness established via uniform bounds on the posterior influence function (see \cite{matsubara2022robust}). It was discussed for generalised PFs in \cite{boustati2020generalised}. We refer to these works for additional details.
\paragraph{Estimation error under well-specified observation likelihoods.}
Complementary to robustness, we consider the error of the WoL PF when the observation likelihood is well specified. Let
\begin{equation}\label{eqn:gauss_lik}
    \ell(y_t\,|\,x_{t})\propto\exp\left(-\frac{1}{2}\|y_t-h(x_t)\|^2_R\right)
\end{equation}
be the well-specified conditionally Gaussian observation likelihood. We focus on the per-particle WoL bootstrap PF, although arguments likely transfer to auxiliary particle filters (see \cite{boustati2020generalised}) and the average-particle WoL PF variant (see \cite{reimann2026mitigating}). We consider the expected absolute error over the random particle system for a fixed observation sequence $y_{1:T}$ and for an arbitrary bounded test function $\varphi\in B(\mathcal{X})$, (Proposition~\ref{thm:error_full}, informal)
\begin{equation*}
    \mathbb{E}\left[\left|\widetilde{\pi}_T^M[\varphi]-\pi_T[\varphi]\right|\right]\lesssim M^{-\frac{1}{2}}+\sum_{t=1}^T\sqrt{\mathrm{Var}\left(\|y_t-h(X_t)\|_R\right)}\,.
\end{equation*}
The proof is a direct error decomposition. The particle approximation error of the generalised posterior is available via \cite[Theorem~1]{boustati2020generalised}, the error of the generalised Bayesian update \eqref{eqn:wce_bayes} is controlled via \cite[Theorem~3.4]{reimann2026mitigating}, and the error propagation in \eqref{eqn:forward} via mixing of the Markov kernel \eqref{eqn:Markov_kernel} \cite{del2001stability,del2004feynman}.

\begin{corollary}[Bounded estimation error]\label{thm:est_err}
        Assume the conditionally Gaussian likelihood \eqref{eqn:gauss_lik} and specify $d_{\ell}(x,y)=\|y-h(x)\|^2_R$ in the IMQ kernel of the per-particle WoL BPF. For any $\varphi\in B(\mathcal{X})$ and arbitrary, fixed sequence of observations $y_{1:T}$ it holds that
    \begin{equation*}
         \mathbb{E}\left[\left|\widetilde{\pi}_T^M[\varphi]-\widetilde{\pi}_T[\varphi]\right|\right]\leq C_{T,q^2}\|\varphi\|_\infty\, M^{-\frac{1}{2}}
    \end{equation*}
    with $C_{T,q^2}<\infty$ where $\mathbb{E}$ denotes the expectation w.r.t. the random particle system for fixed $y_{1:T}$.
\end{corollary}

\begin{proof}
    The corollary is a direct application of \cite[Theorem~1]{boustati2020generalised} via restating generalised PFs as regular PFs with modified likelihoods to apply established theoretical tools in \cite{miguez2013convergence,chopin2020introduction}. Since
    \begin{equation*}
        0\leq k^2(y,x)\|y-h(x)\|^2_R\leq q^2\quad\text{and}\quad 0<k^2(y,x)\leq1
    \end{equation*}
    for all $y\in\mathcal{Y}$ and $x\in\mathcal{X}$, the requirements of \cite[Theorem~1]{boustati2020generalised} are satisfied as the potential
    \begin{equation*}
         \widetilde{\ell}_q(y_t\,|\,x_{t})= \exp\left(2k^2(y_t,x_{t})\log\ell_+(y_t\,|\,x_{t})\right)\quad
    \end{equation*}
    is such that $e^{-q^2}\leq\widetilde{\ell}_q(y_t\,|\,x_{t})\leq1$ for all $t=1,\ldots,T$ and $x_t\in\mathcal{X}$ (see \cite[Assumption~1]{boustati2020generalised}).
\end{proof}

Note, the same argument also provides that the WCE posterior has finite and non-zero normalising constant (see \cite[Lemma~3.3]{reimann2026mitigating}).

\begin{lemma}[Update error propagation]\label{thm:err_prop}
    Assume the Markov kernel in \eqref{eqn:Markov_kernel} satisfies the strong mixing condition
    \begin{equation*}
        f(dx_t\,|\,x_{t-1})\geq\alpha\,f(dx_t\,|\,x'_{t-1})
    \end{equation*}
    for some $\alpha\in(0,1]$ for all $x'_{t-1},x_{t-1}\in\mathcal{X}$ and $t\geq1$. Denote $\widetilde{\alpha}=\frac{2(1-\alpha)}{\alpha}$ and denote via
    \begin{equation*}
        \widetilde{\pi}^0_t(x_t\,|\, y_{1:t})\propto\widetilde{\ell}_q(y_t\,|\,x_{t})\,\pi_{t}(x_{t}\,|\, y_{1:(t-1)})\,,
    \end{equation*}
    the generalised posterior with the forecast obtained via the regular Bayesian filter up to the previous time step. Then, for the Hellinger distance $d^2_H(\nu_1,\nu_2)=\frac{1}{2}\int(\sqrt{d\nu_1}-\sqrt{d\nu_2})^2$, it holds that
    \begin{equation*}
        d_H(\widetilde{\pi}_T,\pi_T)\leq \sum_{t=1}^T \widetilde{\alpha}^{T-t}d_H(\widetilde{\pi}^0_t,\pi_t)\,.
    \end{equation*}
\end{lemma}

\begin{proof}
    Let $d_{TV}(\nu_1,\nu_2)=\sup_{A\in\mathcal{B}(\mathcal{X})}|\nu_1(A)-\nu_2(A)|$. 
    With $p_t=d\widetilde{\mu}_t/d\mu_t$ for the forecasts $\widetilde{\mu}_t$ and $\mu_t$ of $\widetilde{\pi}_{t-1}$ and $\pi_{t-1}$, the shared likelihood in $\widetilde{\pi}_t$ and $\widetilde{\pi}^0_t$ provides $\frac{d\widetilde{\pi}_t}{d\widetilde{\pi}^0_t}\propto p_t$ and
    \begin{align*}
        \sqrt{2}\,d_H(\widetilde{\pi}_t,\widetilde{\pi}^0_t)&\leq\left\|1-\frac{\sqrt{p_t}}{\left\|\sqrt{p_t}\right\|_{L^2(\widetilde{\pi}^0_t)}}\right\|_{L^2(\widetilde{\pi}^0_t)}\leq2\left\|1-p_t\right\|_{L^2(\widetilde{\pi}^0_t)}\\
        &\leq2\sup_{A\in\mathcal{B}(\mathcal{X})}\frac{|\widetilde{\mu}_t(A)-\mu_t(A)|}{\mu_t(A)}\leq\widetilde{\alpha}\,d_{TV}(\widetilde{\pi}_{t-1},\pi_{t-1})\\
        &\leq\sqrt{2}\,\widetilde{\alpha}\,d_H(\widetilde{\pi}_{t-1},\pi_{t-1})
    \end{align*}
    for all $t\geq1$ via the strong mixing condition. The statement follows via backward recursion and applying the triangle inequality
    \begin{equation*}
        d_H(\widetilde{\pi}_{t},\pi_{t})\leq d_H(\widetilde{\pi}^0_t,\pi_t)+ d_H(\widetilde{\pi}_t,\widetilde{\pi}^0_t)\quad\text{and}\quad d_H(\widetilde{\pi}_{0},\pi_{0})=0\,.
    \end{equation*}
\end{proof}
Note, the strong mixing condition does only control exponential error propagation for $\widetilde{\alpha}\leq1\iff\alpha\geq2/3$ and the relation can likely be sharpened.  

\begin{corollary}[Bounded assimilation error]\label{thm:ass_err}
        Assume the conditionally Gaussian likelihood \eqref{eqn:gauss_lik} and specify $d_{\ell}(x,y)=\|y-h(x)\|^2_R$ in the IMQ kernel of the per-particle WoL BPF. Denote the norm of the forecast residual by $\mathcal{E}(y_t,x_t)=\|y_t-h(x_t)\|_R$ and assume $\mathbb{E}_{\mu_t}\left[\mathcal{E}(y_t,X_t)^2\right]<\infty$ for $\mu_t(dx_t)=\pi_{t}(dx_{t}\,|\, y_{1:(t-1)})$. Then for any $t\geq1$,
    \begin{equation*}
        d_H(\widetilde{\pi}^0_t,\pi_t)\leq C_{H,q^2}\,\sqrt{\mathbb{E}_{\mu_t}\left[(\mathcal{E}(y_t,X_t)-q)^2\right]}\,.
    \end{equation*}
    For the oracle choice $q^2=\mathbb{E}_{\mu_t}\left[\mathcal{E}(y_t,X_t)\right]^2$ depending on the arbitrary, fixed observation $y_t$, it holds that
    \begin{equation*}
        d_H(\widetilde{\pi}^0_t,\pi_t)\leq C_{H,q^2}\,\sqrt{\mathrm{Var}_{\mu_t}\left(\mathcal{E}(y_t,X_t)\right)}\,.
    \end{equation*}
\end{corollary}

\begin{proof}
    Via \cite[Theorem~3.4]{reimann2026mitigating}, we obtain the upper bound on the Hellinger distance
    \begin{equation*}
        d_H(\widetilde{\pi}^0_t,\pi_t)\leq C_{H,q^2}\left\|\left(1-\sqrt{2}k(y_t,x_t)\right)\mathcal{E}(y_t,x_t)\right\|_{L^2(\mu_t)}\,.
    \end{equation*}
    We rewrite
    \begin{equation*}
        1-\sqrt{2}k(y,x)=\frac{\sqrt{q^2+\mathcal{E}^2(y,x)}-\sqrt{2q^2}}{\sqrt{q^2+\mathcal{E}^2(y,x)}}
    \end{equation*}
    and obtain
    \begin{equation*}
        \left\|\left(1-\sqrt{2}k(y_t,x_t)\right)\mathcal{E}(y_t,x_t)\right\|^2_{L^2(\mu_t)}\leq\mathbb{E}_{\mu_t}\left[\left(\mathcal{E}(y_t,X_t)-q\right)^2\right]
    \end{equation*}
    since $\frac{\mathcal{E}(y,x)}{\sqrt{q^2+\mathcal{E}^2(y,x)}}\leq1$ and $\left|\sqrt{q^2+\mathcal{E}^2(y,x)}-\sqrt{2q^2}\right|\leq|\mathcal{E}(y,x)-q|$. The quadratic risk $\mathbb{E}_{\mu_t}\left[(\mathcal{E}(y_t,X_t)-q)^2\right]$ is minimised by the expectation, so $q=\mathbb{E}_{\mu_t}\left[\mathcal{E}(y_t,X_t)\right]$, leading to the second statement.
\end{proof}

\begin{proposition}[Estimation error for well-specified observation noise]\label{thm:error_full}
    Given the assumptions of Corollary~\ref{thm:est_err}, Lemma~\ref{thm:err_prop}, and Corollary~\ref{thm:ass_err}. Then
    \begin{align*}
        \mathbb{E}\left[\left|\widetilde{\pi}_T^M[\varphi]-\pi_T[\varphi]\right|\right]&\leq  C_{T,q^2}\|\varphi\|_\infty\, M^{-\frac{1}{2}}\\
        &\quad+C_{q^2}\|\varphi\|_\infty\,\sum_{t=1}^T \widetilde{\alpha}^{T-t}\,\sqrt{\mathbb{E}_{\mu_t}\left[(\mathcal{E}(y_t,X_t)-q)^2\right]}
    \end{align*}
    with constants $C_{T,q^2},C_{q^2}<\infty$ independent of $M$. With the time-dependent oracle choice $q_t^2=\mathbb{E}_{\mu_t}\left[\mathcal{E}(y_t,X_t)\right]^2$ in the IMQ kernel at time $t\geq1$, the upper bound reduces to
    \begin{equation*}
        \mathbb{E}\left[\left|\widetilde{\pi}_T^M[\varphi]-\pi_T[\varphi]\right|\right]\leq C_{T,q_{1:T}^2}\,\|\varphi\|_\infty\left(M^{-\frac{1}{2}}+\sum_{t=1}^T \widetilde{\alpha}^{T-t}\,\sqrt{\mathrm{Var}_{\mu_t}\left(\mathcal{E}(y_t,X_t)\right)}\right)\,.
    \end{equation*}
\end{proposition}

\begin{proof}
    We employ Corollary~\ref{thm:est_err} and Lemma~\ref{thm:err_prop}, and observe 
    \begin{align*}
        \mathbb{E}\left[\left|\widetilde{\pi}_T^M[\varphi]-\pi_T[\varphi]\right|\right]&\leq\mathbb{E}\left[\left|\widetilde{\pi}_T^M[\varphi]-\widetilde{\pi}_T[\varphi]\right|\right]+\left|\widetilde{\pi}_T[\varphi]-\pi_T[\varphi]\right|\\
        &\leq C_{T,q^2}\|\varphi\|_\infty\, M^{-\frac{1}{2}}+2\sqrt{2}\|\varphi\|_\infty\,\sum_{t=1}^T \widetilde{\alpha}^{T-t}\,d_H(\widetilde{\pi}^0_t,\pi_t)
    \end{align*}
    since the Hellinger distance upper bounds the absolute error of expectations of bounded test functions \cite{gibbs2002choosing,law2015data} via
    \begin{equation*}
        \left|\widetilde{\pi}_T[\varphi]-\pi_T[\varphi]\right|\leq 2\sqrt{2}\|\varphi\|_\infty d_H(\widetilde{\pi}_T,\pi_T)\,.
    \end{equation*}
    It remains to apply Corollary~\ref{thm:ass_err} and both statements follow.
\end{proof}
Both upper bounds extend to the $L^p$ error with $p\geq1$, since \cite[Theorem~1]{boustati2020generalised} holds in $L^p$ and the Hellinger bound on the second error term still applies \cite{law2015data}.

The error bound isolates the effect of the test function, the particle approximation, and the sub-optimality of the weighted cross-entropy posterior in the well-specified model. The oracle choice $q_t^2=\left(\mathbb{E}_{\mu_t}\left[\mathcal{E}(y_t,X_t)\right]\right)^2$ only serves the analysis, as it does not maintain posterior robustness. In practice, we instead employ the default choice $q^2=d_y$ \cite{reimann2026robEnKF}.

\section{Simulation study}\label{sec:sim}
The simulation experiments focus on the compatibility and interaction of the WoL PF with advanced practice in the assimilation step. We evaluate robustness and filter stability in conjunction with the number of particles to investigate whether the WoL PF can avoid filter divergence without a significant increase in computational budget.

\paragraph{Modelling misspecification.}
In each experiment we compare inference under the well-specified model and  under observation noise misspecification. The latter is simulated via contaminated observations 
\begin{equation*}
    Y^{\lambda}_t=h(x^\dagger_t)+R^{\frac{1}{2}}\varepsilon_t^{\lambda}\quad\text{with}\quad
    \varepsilon_t^{\lambda}\sim 0.75\,\mathcal{N}(0,\mathbf{I}_{d_y\times d_y})+0.25\,\mathcal{N}(0,\lambda^2\,\mathbf{I}_{d_y\times d_y}),\ \lambda\geq1\,.
\end{equation*}

\paragraph{Evaluation metrics.} 
For $M_\mathrm{MC}$-many repetitions, we report the median of the unbiased (fair) ensemble CRPS (continuous ranked probability score; \cite{ferro2014fair}) and the $25\%$--$75\%$ range. Since the median CRPS is mainly governed by whether the filter remains stable or diverges, we additionally report the relative frequency of repetitions with diverged filtering runs for the SEIR and Lorenz-63 experiments. A filtering run counts as diverged if its RMSE over time exceeds a predetermined threshold. To capture variability of the relative frequency, we report the $95\%$ Wilson interval \cite{wilson1927probable}.
\subsection{Multiplicative noise in a SEIR model}
We consider a population fraction SEIR model with time-varying transmission rate given by
\begin{equation*}
    \frac{d}{dt}S_t=-\beta_t\,S_tI_t\qquad\frac{d}{dt}E_t=\beta_t\,S_tI_t-\alpha\,E_t\qquad\frac{d}{dt}I_t=\alpha\,E_t-\gamma\,I_t\qquad\frac{d}{dt}R_t=\gamma\,I_t
\end{equation*}
with known incubation rate $\alpha=0.25$ and unknown recovery rate $\gamma\sim\mathcal{U}(0.1,0.3)$. The time-varying transmission rate is given by $\beta_t=b_t\,\widetilde{\beta}_t$ with $b_t\sim_{iid}\log\mathcal{N}(-5\cdot10^{-3},0.1^2)$ ($\mathbb{E}[b_t]=1$) and
\begin{equation*}
    \widetilde{\beta}_t=\min\left\{\beta_0,\,0.25+\frac{\beta_0-0.25}{1+\exp[0.1(t-30)]}+10^{-2}\cdot\max\left\{0,\, t-30\right\}\right\}
\end{equation*}
with $\beta_0\sim\mathcal{U}(0.3,0.9)$. The choice of $\widetilde{\beta}_t$ models intervention \cite{dehning2020inferring} and the stochastic fluctuation $b_t$ is supposed to account for additional (societal) factors \cite{dureau2013capturing}.

The initial state $x^\dagger_0=(S_0,E_0,I_0,R_0,\beta_0,\gamma)^T$ is generated via sampling according to $E_0,I_0\sim\mathcal{U}(0.5\cdot10^{-4},1.5\cdot10^{-4})$, $S_0=1-E_0-I_0$ and $R_0=0$ in addition to draws from $\beta_0$ and $\gamma$.

Observations are generated every $0.5$ time units over a time window $[0,150]$. The observation operator is given by $h(x_t)=\log(0.2\,I_t)$ modelling the assumption that only $20\%$ of infections are reported and $R=0.25^2$. Note, $Y_t\sim\mathcal{N}\left(\log(0.2\,I_t),0.25^2\right)$ is designed such that $\widetilde{Y}_t=\exp(Y_t)=0.2\eta\,I_t$, where $\eta$ has median $1$, and suits a multiplicative contamination model \cite{simpson2022critical} with $\lambda=10$.

The regular BPF and the average-particle WoL BPF draw their initial ensemble akin to the true initial state up to $\beta_0$, which is shared by all particles and set to the mean of the initial draws. Resampling is done after every assimilation via systematic resampling (see \cite{douc2005comparison}). Particle rejuvenation (see \cite{reich2015probabilistic}) is applied to the recovery rate $\gamma$ via replacement with $\gamma^{(i)}=u_i\,\widehat{\gamma}_M$ for $u_i\sim_{iid}\mathcal{U}(0.5,1.5)$ and $\widehat{\gamma}_M$ the previous particle average. The IMQ kernel $k$ employs an adjusted average-particle variant $\|y_t-\bar{h}_t\|^2_{R+P^f_M}$ with particle mean $\bar{h}_t=\frac{1}{M}\sum_{i=1}^Mh(\widetilde{x}_t^{(i)})$ and $P^f_M$ the corresponding empirical forecast variance.

The SEIR equations are evaluated for the ground truth and all PFs via an explicit Euler scheme with $\Delta t=0.01$. At each time step, $b_t$ is drawn and $\beta_t$ computed, which in effect makes this an Euler--Maruyama-type discretisation with multiplicative noise on the transmission rate.

\begin{figure}[tb]
    \centering
    \includegraphics[width=1\linewidth]{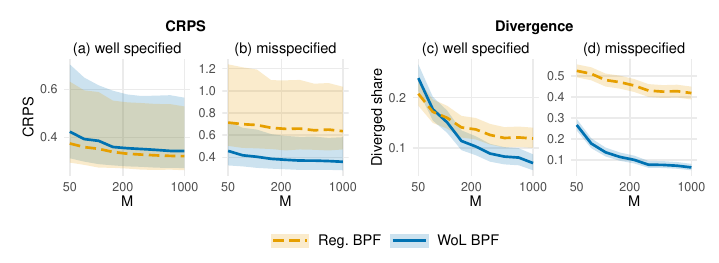}
    \caption{Median CRPS of $\mathcal{R}_t$ for $t<50$ (a, b) and share of diverged repetitions (c, d), i.e. RMSE of $\mathcal{R}_t$ above $2$, over $M_\mathrm{MC}=1000$ repetitions of the regular and the WoL BPF for different ensemble sizes $M$ (log scale), with well-specified (a, c) and misspecified (b, d) observations. Bands show the $25\%$--$75\%$ range over the repetitions (a, b) and the $95\%$ Wilson interval (c, d).}
    \label{fig:SEIR}
\end{figure}

The CRPS of the time-varying reproduction number $\mathcal{R}_t=\frac{\beta_t}{\gamma}$ is evaluated for $t<50$ ($\mathcal{R}_t$ is only identifiable from $I_t$ while incidence is high; see \cite{cori2013new}) and a filter is considered diverged if the root of the time-averaged squared error of $\mathcal{R}_t$ exceeds $2$. The results are reported in Fig.~\ref{fig:SEIR}. 

The problem is challenging and generally leads to large variation between repetitions. We observe the robustness of the WoL BPF especially in terms of filter stability. Furthermore, the weighting appears to improve stability also in the well-specified case for moderate to large $M$, yet lags behind in CRPS. 
\subsection{Tempering in a Lorenz-63 model}
We follow the simulation setup in \cite{lang2022bayesian} for the Lorenz-63 model \cite{lorenz1963deterministic}
\begin{equation*}
    \frac{d}{dt}x_{1;t}=\sigma(x_{2;t}-x_{1;t})\qquad\frac{d}{dt}x_{2;t}=x_{1;t}(\rho-x_{3;t})-x_{2;t}\qquad\frac{d}{dt}x_{3;t}=x_{1;t}x_{2;t}-\beta x_{3;t}
\end{equation*}
with parameters $\sigma=10$, $\rho=28$ and $\beta=8/3$. The system is integrated by a fourth-order Runge--Kutta scheme with $\Delta t=0.01$ and after each time step model noise $\sqrt{\Delta t}\,\xi_t$, $\xi_t\sim_{iid}\mathcal{N}(0,0.1^2\,\mathbf{I}_{3\times3})$ is added. The ground truth trajectory is always initialised from $x^\dagger_0=(1.508870,-1.531271,25.46091)$.

All three components are observed every $0.2$ time units over a time window $[0,10]$ via the identity observation operator $h(x)=x$ with $R=0.1^2\,\mathbf{I}_{3\times3}$ and contaminations are generated with $\lambda=27.5$.

The regular BPF, the tempered BPF, and the WoL-tempered BPF draw their initial ensemble via $x^\dagger_0+\mathcal{N}(0,\mathbf{I}_{3\times3})$. The regular BPF employs multinomial resampling (see \cite{douc2005comparison}). The tempered BPF of \cite{lang2022bayesian} chooses the temperature increments by bisection such that the ESS equals $0.8\,M$, and employs multinomial resampling and particle rejuvenation via the MCMC step in \cite[Eq.~(14)]{lang2022bayesian} with correlation parameter $0.5$ (instead of $0.99$; improved mixing), repeated until at least $0.8\,M$ particles are distinct (at most $20$ attempts). The WoL-tempered BPF is identical, but tempers up to the average-particle weight $2k^2(y_t,\bar{x}_t)$ with distance $\|y_t-\bar{x}_t\|^2_{R+P^f_M}$ and $P^f_M$ the weighted empirical forecast covariance.

\begin{figure}[tb]
    \centering
    \includegraphics[width=1\linewidth]{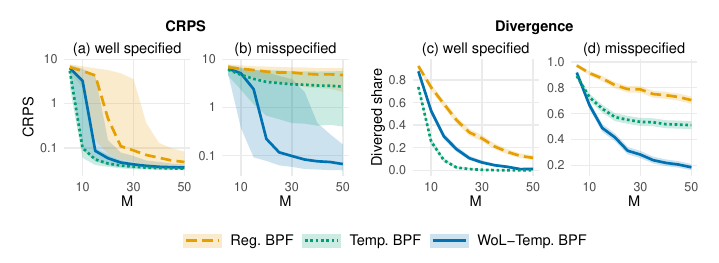}
    \caption{Median CRPS (log scale; a, b) and share of diverged repetitions (c, d), i.e. RMSE above $3$, over $M_\mathrm{MC}=1000$ repetitions of the regular BPF, the tempered BPF, and the WoL-tempered BPF for different ensemble sizes $M$, with well-specified (a, c) and misspecified (b, d) observations. Bands show the $25\%$--$75\%$ range over the repetitions (a, b) and the $95\%$ Wilson interval (c, d).}
    \label{fig:Lor63}
\end{figure}

The CRPS is averaged over the three components and over time and a run is considered diverged if its time-averaged RMSE exceeds $3$. The results are reported in Fig.~\ref{fig:Lor63}.

We observe that a repetition either manages to track the true signal sufficiently or diverges. Hence, the medians rapidly drop once the relative frequency of diverged repetitions falls below $0.5$. In the well-specified case, the tempered BPF performs best. The WoL-tempered BPF is close in accuracy when it remains stable, but diverges more often for small ensembles. In the well-specified model, the tempered BPF starts to remain stable in the majority of repetitions from $M=10$ onwards, yet does not manage to stabilise in the majority of cases for any $M\leq50$ under misspecification. The WoL-tempered BPF falls below a share of $50\%$ diverged repetitions for $M\geq15$ in both cases with slightly reduced accuracy in signal estimation in the well-specified case.
\subsection{Localisation in a Lorenz-96 model}
We follow the simulation setup in \cite[Sect.~5]{schenk2022two} for the Lorenz-96 model \cite{lorenz1996predictability}
\begin{equation*}
    \frac{d}{dt}x_{i;t}=(x_{i+1;t}-x_{i-2;t})\,x_{i-1;t}-x_{i;t}+F,\qquad i=1,\dots,40,
\end{equation*}
with periodic boundaries $x_{i;t}=x_{i+40;t}$ and indices taken modulo $40$, also in the localisation. The ground truth signal process is deterministic with $F=8$ and starts after an initial burn-in. The filters employ a misspecified forecast model with assumed stochastic forcing $F\sim_{iid}\mathcal{N}(8.5,1)$ (for each component, particle and time step; deviating from deterministic $F=8.5$ in \cite{schenk2022two}). Both are integrated by a fourth-order Runge--Kutta scheme with $\Delta t=0.05$.

Every second component $x_{1;t},x_{3;t},\dots,x_{39;t}$, so $d_y=20$, is observed every $0.5$ time units over a time window $[0,500]$ with $R=0.5^2\,\mathbf{I}_{20\times20}$, and contaminations are generated with $\lambda=27.5$. The first $100$ assimilation cycles serve as spin-up and are excluded from the evaluation.

Both filters draw their initial ensemble via $x^\dagger_0+u$, $u\sim\mathcal{U}([-1,1]^{40})$, and employ the localisation radius $L=4$ as in \cite{schenk2022two}, with Gaspari--Cohn \cite{gaspari1999construction} tapered $\widetilde{R}_j$ of the local $R_{[j]}$. Stratified resampling with an adaptive spread of the redrawn particles is employed with the same parameters as in \cite[Sect.~3.2.3]{schenk2022two} ($\rho_0=1$, $\rho_1=1.4$, $c_0=0.8$, $c_1=1.2$, $\alpha=0.05$).

The WoL LMCPF employs weights for each mixture component (per-particle) at each state component individually (local) via $2k^2\left(y_{[j];t},\widetilde{x}^{(i)}_t\right)\widetilde{R}^{-1}_j$ with distance 
\begin{equation*}
    d_{\ell}(\widetilde{x}^{(i)}_t,y_{[j];t})=\|y_{[j];t}-H_{[j]}\widetilde{x}^{(i)}_t\|^2_{\widetilde{S}_j},\qquad \widetilde{S}_j=\widetilde{R}_j+H_{[j]}B_t(\kappa)H_{[j]}^T
\end{equation*}
and $H_{[j]}$ the localising observation operator. Since each particle is the mean of a Gaussian mixture component, we standardise including the corresponding pseudo-forecast covariance $B_t(\kappa)$ (see \cite{reimann2026robEnKF}). The Gaspari--Cohn weights in $\widetilde{R}_j$ reduce the information of distant observations and $q^2$ is instead chosen as the effective number of local observations $d^{\mathrm{eff}}_{y,j}=\mathrm{tr}\left(\widetilde{S}_j^{-1}S_j\right)$ with $S_j=R_{[j]}+H_{[j]}B_t(\kappa)H_{[j]}^T$.

\begin{figure}[tb]
    \centering
    \includegraphics[width=1\linewidth]{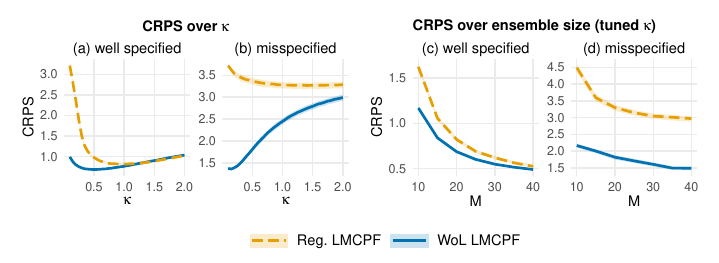}
    \caption{Median CRPS (a--d) over $M_\mathrm{MC}=250$ repetitions of the regular and the WoL LMCPF with well-specified (a, c) and misspecified (b, d) observations. (a, b) consider the forecast inflation parameter $\kappa$ for a fixed ensemble size $M=20$. (c, d) consider the ensemble size $M$ with $\kappa$ chosen to minimise the average CRPS on separate well-specified tuning runs. Bands show the $25\%$--$75\%$ range over the repetitions.}
    \label{fig:Lor96}
\end{figure}

We investigate different choices of forecast inflation $\kappa$ on a grid $\{0.1,0.15,\dots,2\}$ for a fixed number of particles $M=20$ and different numbers of particles $M\in\{10,15,\dots,40\}$, where for each $M$ and PF the inflation $\kappa$ is chosen via $100$ repetitions with well-specified observations and the minimal average CRPS over $\kappa\in\{0.3,0.35,\dots,1.5,2,2.5\}$. The ensemble CRPS is averaged over all state components and over time. The results are reported in Fig.~\ref{fig:Lor96}.

In the well-specified case, the WoL LMCPF attains a lower CRPS for small to moderate $\kappa$ with its optimum at a smaller $\kappa$ ($0.5$ compared to $0.95$), while both LMCPF variants coincide for $\kappa\gtrsim1$. Under misspecification, the regular LMCPF maintains a high CRPS for all $\kappa$ inspected, while the WoL LMCPF achieves a lower CRPS for every $\kappa$, most pronounced for small $\kappa$. Over the ensemble size, the tuned $\kappa$ decreases with $M$ for both variants (regular LMCPF $1.3$ to $0.65$, WoL LMCPF $0.65$ to $0.35$). Additionally, we again observe the robustness of the WoL LMCPF.
\section{Discussion and conclusion}\label{sec:disc_conc}
The WoL PF complements existing approaches at little extra cost by providing the intended robustness and increased stability under observation contamination. Since robustness requires a more conservative information intake, some increase in the number of particles can be required to maintain accurate state estimation. This is the particle filter counterpart to the robustness-stability trade-off discussed in \cite{reimann2026robEnKF}. In the well-specified case, the WoL variants require slightly increased ensemble sizes to remain stable (WoL-tempered BPF) or retain a small error offset (WoL BPF in the SEIR model). This aligns with Proposition~\ref{thm:error_full}, as the sub-optimality term does not vanish with $M$ but shrinks with the forecast spread of the residual norm.

The LMCPF variants in the Lorenz-96 experiment with a misspecified forecast model additionally introduce the interaction of the forecast inflation $\kappa$ and the WoL weight function $k$. We observe that their combination improves accuracy under well-specified and contaminated observations, at a smaller tuned $\kappa$ for the WoL variant. Note that $\kappa$ was tuned on runs with well-specified observations and the misspecified forecast model, and this choice transfers to contaminated observations while maintaining the advantage.

The WoL weight function $k$ and the distance $d_\ell$  are design choices that depend on the context, as the different standardisations in Sect.~\ref{sec:sim} illustrate (see also \cite[Sect.~3.3]{duran2024outlier}). The theoretical analysis in Proposition~\ref{thm:error_full} employs a strong mixing condition for error propagation as well as an oracle choice of tuning parameter $q_t$ whereas the experiments employ heuristic choices of $q$ in \cite{reimann2026robEnKF}. This heuristic was observed to be limited for non-linear observation operators \cite{reimann2026mitigating} and further work on the choice of $q$ in more challenging settings is required. Additionally, the WoL approach remains to be explored in conjunction with further practice, such as nudging for model misspecification \cite{gonzalez2025nudging}, auxiliary particle filters \cite{pitt1999filtering} or particle--Kalman filter hybrids \cite{frei2013bridging}.
\begin{credits}
\subsubsection{\ackname} We thank Jan Fuhrmann for helpful discussions on the SEIR model.
This work has been funded by Deutsche Forschungsgemeinschaft (DFG) -- Project-ID 318763901 -- SFB1294. The first author's attendance at MCQMC 2026 was funded by the Heidelberg Graduate School for Mathematical and Computational Methods for the Sciences (HGS MathComp).

\subsubsection{Code availability.}
All code was implemented in \texttt{R}~4.5.1, with computationally expensive functions in C++ via \texttt{Rcpp}~1.1.1 and \texttt{RcppArmadillo}~15.2.4-1. Repetitions were run in parallel with \texttt{future}~1.69.0 and \texttt{future.apply}~1.20.2. The code is available on request.

\subsubsection{Declaration of generative AI use.}
Claude Opus 5.5 by Anthropic was used in the final revision stage to review a previous draft for theoretical inconsistencies, ambiguities and oversights as well as to point out spelling, grammar and notation issues. The proof of Lemma~\ref{thm:err_prop} was adjusted to include the strong mixing condition instead of exponential blow-up. Parts of an earlier \texttt{R} code base were translated into \texttt{Rcpp}, function tests were added and additional evaluation metrics were implemented as well as earlier \texttt{ggplot2}~4.0.2 graphics were revised. All AI-assisted content was checked by the authors: code was validated against test cases, proofs were verified, and every change to the manuscript was made by the authors.

\subsubsection{\discintname}
The authors have no competing interests to declare that are relevant to the content of this article.
\end{credits}


\begin{thebibliography}{10}
\providecommand{\url}[1]{\texttt{#1}}
\providecommand{\urlprefix}{URL }
\providecommand{\doi}[1]{https://doi.org/#1}

\bibitem{altamirano2023robust}
Altamirano, M., Briol, F.X., Knoblauch, J.: Robust and scalable {B}ayesian online changepoint detection. In: Krause, A., Brunskill, E., Cho, K., Engelhardt, B., Sabato, S., Scarlett, J. (eds.) Proceedings of the 40th International Conference on Machine Learning. Proceedings of Machine Learning Research, vol.~202, pp. 642--663. PMLR (23--29 Jul 2023), \url{https://proceedings.mlr.press/v202/altamirano23a.html}

\bibitem{altamirano2023robust2}
Altamirano, M., Briol, F.X., Knoblauch, J.: Robust and conjugate {G}aussian process regression. In: Salakhutdinov, R., Kolter, Z., Heller, K., Weller, A., Oliver, N., Scarlett, J., Berkenkamp, F. (eds.) Proceedings of the 41st International Conference on Machine Learning. Proceedings of Machine Learning Research, vol.~235, pp. 1155--1185. PMLR (21--27 Jul 2024), \url{https://proceedings.mlr.press/v235/altamirano24a.html}

\bibitem{anderson2012optimal}
Anderson, B.D., Moore, J.B.: Optimal filtering. Dover Publications (2012)

\bibitem{beskos2014stability}
Beskos, A., Crisan, D., Jasra, A.: {On the stability of sequential Monte Carlo methods in high dimensions}. The Annals of Applied Probability  \textbf{24}(4),  1396--1445 (2014). \doi{10.1214/13-AAP951}

\bibitem{bissiri2016general}
Bissiri, P.G., Holmes, C.C., Walker, S.G.: A general framework for updating belief distributions. Journal of the Royal Statistical Society Series B: Statistical Methodology  \textbf{78}(5),  1103--1130 (2016)

\bibitem{boustati2020generalised}
Boustati, A., Akyildiz, O.D., Damoulas, T., Johansen, A.M.: Generalised {B}ayesian filtering via sequential {M}onte {C}arlo. Advances in Neural Information Processing Systems  \textbf{33},  418--429 (2020)

\bibitem{chopin2020introduction}
Chopin, N., Papaspiliopoulos, O.: An introduction to sequential {M}onte {C}arlo. Springer Series in Statistics, Springer (2020)

\bibitem{cori2013new}
Cori, A., Ferguson, N.M., Fraser, C., Cauchemez, S.: A new framework and software to estimate time-varying reproduction numbers during epidemics. American Journal of Epidemiology  \textbf{178}(9),  1505--1512 (2013)

\bibitem{dehning2020inferring}
Dehning, J., Zierenberg, J., Spitzner, F.P., Wibral, M., Neto, J.P., Wilczek, M., Priesemann, V.: Inferring change points in the spread of {COVID}-19 reveals the effectiveness of interventions. Science  \textbf{369}(6500),  eabb9789 (2020)

\bibitem{del2004feynman}
Del~Moral, P.: Feynman-Kac formulae: genealogical and interacting particle systems with applications. Springer (2004)

\bibitem{del2001stability}
Del~Moral, P., Guionnet, A.: On the stability of interacting processes with applications to filtering and genetic algorithms. Annales de l'Institut Henri Poincar{\'e} (B) Probability and Statistics  \textbf{37}(2),  155--194 (2001)

\bibitem{douc2005comparison}
Douc, R., Capp{\'e}, O.: Comparison of resampling schemes for particle filtering. In: Proceedings of the 4th International Symposium on Image and Signal Processing and Analysis (ISPA 2005). pp. 64--69. IEEE (2005)

\bibitem{duran2024outlier}
Duran-Martin, G., Altamirano, M., Shestopaloff, A., S\'{a}nchez-Betancourt, L., Knoblauch, J., Jones, M., Briol, F.X., Murphy, K.P.: Outlier-robust {K}alman filtering through generalised {B}ayes. In: Salakhutdinov, R., Kolter, Z., Heller, K., Weller, A., Oliver, N., Scarlett, J., Berkenkamp, F. (eds.) Proceedings of the 41st International Conference on Machine Learning. Proceedings of Machine Learning Research, vol.~235, pp. 12138--12171. PMLR (21--27 Jul 2024), \url{https://proceedings.mlr.press/v235/duran-martin24a.html}

\bibitem{dureau2013capturing}
Dureau, J., Kalogeropoulos, K., Baguelin, M.: Capturing the time-varying drivers of an epidemic using stochastic dynamical systems. Biostatistics  \textbf{14}(3),  541--555 (2013)

\bibitem{elvira2022rethinking}
Elvira, V., Martino, L., Robert, C.P.: Rethinking the effective sample size. International Statistical Review  \textbf{90}(3),  525--550 (2022)

\bibitem{evensen2009data}
Evensen, G.: Data assimilation: the ensemble {K}alman filter. Springer (2009)

\bibitem{evensen2022data}
Evensen, G., Vossepoel, F.C., van Leeuwen, P.J.: Data assimilation fundamentals: A unified formulation of the state and parameter estimation problem. Springer Nature (2022)

\bibitem{ferro2014fair}
Ferro, C.A.: Fair scores for ensemble forecasts. Quarterly Journal of the Royal Meteorological Society  \textbf{140}(683),  1917--1923 (2014)

\bibitem{frei2013bridging}
Frei, M., K{\"u}nsch, H.R.: Bridging the ensemble {K}alman and particle filters. Biometrika  \textbf{100}(4),  781--800 (2013)

\bibitem{gaspari1999construction}
Gaspari, G., Cohn, S.E.: Construction of correlation functions in two and three dimensions. Quarterly Journal of the Royal Meteorological Society  \textbf{125}(554),  723--757 (1999)

\bibitem{gibbs2002choosing}
Gibbs, A.L., Su, F.E.: On choosing and bounding probability metrics. International Statistical Review  \textbf{70}(3),  419--435 (2002)

\bibitem{gonzalez2025nudging}
Gonz{\'a}lez, F., Akyildiz, O.D., Crisan, D., M{\'\i}guez, J.: Nudging state-space models for {B}ayesian filtering under misspecified dynamics. Statistics and Computing  \textbf{35}(4), ~112 (2025)

\bibitem{gordon1993novel}
Gordon, N.J., Salmond, D.J., Smith, A.F.: Novel approach to nonlinear/non-{G}aussian {B}ayesian state estimation. In: IEE Proceedings F (Radar and Signal Processing). vol.~140, pp. 107--113. IET (1993)

\bibitem{hunt2007efficient}
Hunt, B.R., Kostelich, E.J., Szunyogh, I.: Efficient data assimilation for spatiotemporal chaos: A local ensemble transform {K}alman filter. Physica D: Nonlinear Phenomena  \textbf{230}(1-2),  112--126 (2007)

\bibitem{jewson2018principles}
Jewson, J., Smith, J.Q., Holmes, C.: Principles of {B}ayesian inference using general divergence criteria. Entropy  \textbf{20}(6), ~442 (2018)

\bibitem{kalman1960new}
{K}alman, R.E.: A new approach to linear filtering and prediction problems. Journal of Basic Engineering  \textbf{82}(1),  35--45 (1960)

\bibitem{kantas2014sequential}
Kantas, N., Beskos, A., Jasra, A.: Sequential Monte Carlo methods for high-dimensional inverse problems: A case study for the {N}avier--{S}tokes equations. SIAM/ASA Journal on Uncertainty Quantification  \textbf{2}(1),  464--489 (2014)

\bibitem{knoblauch2019generalized}
Knoblauch, J., Jewson, J., Damoulas, T.: Generalized variational inference: Three arguments for deriving new posteriors. arXiv preprint arXiv:1904.02063  (2019)

\bibitem{kullback1997information}
Kullback, S.: Information Theory and Statistics. Wiley publication in mathematical statistics, Wiley (1959)

\bibitem{lang2022bayesian}
Lang, O., Van~Leeuwen, P.J., Crisan, D., Potthast, R.: {B}ayesian inference for fluid dynamics: a case study for the stochastic rotating shallow water model. Frontiers in Applied Mathematics and Statistics  \textbf{8},  949354 (2022)

\bibitem{law2015data}
Law, K., Stuart, A., Zygalakis, K.: Data assimilation: a mathematical introduction, Texts in Applied Mathematics, vol.~62. Springer (2015)

\bibitem{lorenz1963deterministic}
{L}orenz, E.N.: Deterministic nonperiodic flow. Journal of the Atmospheric Sciences  \textbf{20}(2),  130--141 (1963). \doi{10.1175/1520-0469(1963)020<0130:DNF>2.0.CO;2}

\bibitem{lorenz1996predictability}
{L}orenz, E.N.: Predictability: A problem partly solved. In: Proceedings of the Seminar on Predictability. vol.~1, pp. 1--18. ECMWF, Reading, UK (1996)

\bibitem{mahalanobis2018generalized}
Mahalanobis, P.: On the generalized distance in statistics. Proceedings of the National Institute of Science of India  \textbf{2},  49--55 (1936)

\bibitem{matsubara2022robust}
Matsubara, T., Knoblauch, J., Briol, F.X., Oates, C.J.: Robust generalised {B}ayesian inference for intractable likelihoods. Journal of the Royal Statistical Society Series B: Statistical Methodology  \textbf{84}(3),  997--1022 (2022)

\bibitem{mcallester1998some}
McAllester, D.A.: Some {PAC}-{B}ayesian theorems. In: Proceedings of the eleventh annual Conference on Computational Learning Theory. pp. 230--234 (1998)

\bibitem{miguez2013convergence}
M{\'\i}guez, J., Crisan, D., Djuri{\'c}, P.M.: On the convergence of two sequential {M}onte {C}arlo methods for maximum a posteriori sequence estimation and stochastic global optimization. Statistics and Computing  \textbf{23},  91--107 (2013)

\bibitem{penny2016local}
Penny, S.G., Miyoshi, T.: A local particle filter for high-dimensional geophysical systems. Nonlinear Processes in Geophysics  \textbf{23}(6),  391--405 (2016)

\bibitem{pitt1999filtering}
Pitt, M.K., Shephard, N.: Filtering via simulation: Auxiliary particle filters. Journal of the American Statistical Association  \textbf{94}(446),  590--599 (1999)

\bibitem{potthast2019localized}
Potthast, R., Walter, A., Rhodin, A.: A localized adaptive particle filter within an operational {NWP} framework. Monthly Weather Review  \textbf{147}(1),  345--362 (2019)

\bibitem{reich2015probabilistic}
Reich, S., Cotter, C.: Probabilistic forecasting and {B}ayesian data assimilation. Cambridge University Press (2015)

\bibitem{reimann2026robEnKF}
Reimann, H., Reich, S.: Robust ensemble {K}alman filtering under observation noise misspecification (2026), \url{https://arxiv.org/abs/2605.26881}

\bibitem{reimann2026mitigating}
Reimann, H., Urbainczyk, S., Latz, J., Teckentrup, A.L.: Mitigating surrogate model error in inverse problems via generalised {B}ayesian inference (2026), \url{https://arxiv.org/abs/2611.37411}

\bibitem{rojahn2023particle}
Rojahn, A., Schenk, N., Van~Leeuwen, P.J., Potthast, R.: Particle filtering and {G}aussian mixtures--on a localized mixture coefficients particle filter {(LMCPF)} for global {NWP}. Journal of the Meteorological Society of Japan. Ser. II  \textbf{101}(4),  233--253 (2023)

\bibitem{schenk2022two}
Schenk, N., Potthast, R., Rojahn, A.: On two localized particle filter methods for {L}orenz 1963 and 1996 models. Frontiers in Applied Mathematics and Statistics  \textbf{8},  920186 (2022)

\bibitem{simpson2022critical}
Simpson, R.B., Lauren, B.N., Schipper, K.H., McCann, J.C., Tarnas, M.C., Naumova, E.N.: Critical periods, critical time points and day-of-the-week effects in {COVID}-19 surveillance data: An example in {M}iddlesex {C}ounty, {M}assachusetts, {USA}. International Journal of Environmental Research and Public Health  \textbf{19}(3), ~1321 (2022)

\bibitem{sisson2011likelihood}
Sisson, S.A., Fan, Y.: Likelihood-free {MCMC}. In: Brooks, S., Gelman, A., Jones, G.L., Meng, X.L. (eds.) Handbook of Markov Chain Monte Carlo, pp. 313--335. Chapman \& Hall/CRC (2011)

\bibitem{van2015nonlinear}
Van~Leeuwen, P.J., Cheng, Y., Reich, S.: Nonlinear data assimilation, Frontiers in Applied Dynamical Systems: Reviews and Tutorials, vol.~2. Springer (2015)

\bibitem{van2019particle}
Van~Leeuwen, P.J., K{\"u}nsch, H.R., Nerger, L., Potthast, R., Reich, S.: Particle filters for high-dimensional geoscience applications: A review. Quarterly Journal of the Royal Meteorological Society  \textbf{145}(723),  2335--2365 (2019)

\bibitem{vetra2018state}
Vetra-Carvalho, S., Van~Leeuwen, P.J., Nerger, L., Barth, A., Altaf, M.U., Brasseur, P., Kirchgessner, P., Beckers, J.M.: State-of-the-art stochastic data assimilation methods for high-dimensional non-{G}aussian problems. Tellus A: Dynamic Meteorology and Oceanography  \textbf{70}(1),  1--43 (2018)

\bibitem{wilson1927probable}
Wilson, E.B.: Probable inference, the law of succession, and statistical inference. Journal of the American Statistical Association  \textbf{22}(158),  209--212 (1927)

\bibitem{zellner1988optimal}
Zellner, A.: Optimal information processing and {B}ayes's theorem. The American Statistician  \textbf{42}(4),  278--280 (1988)

\end{thebibliography}
%
%

\end{document}